\documentclass[a4paper,11pt]{article}
\usepackage[utf8]{inputenc}
\usepackage[T1]{fontenc}
\usepackage{amsmath,amssymb}
\usepackage{geometry}
\usepackage{graphicx}
\usepackage[dvipsnames]{xcolor}
\usepackage{tikz}
\usetikzlibrary{patterns}
\usepackage{enumitem}
\usepackage[colorlinks=true,linkcolor=blue,citecolor=blue,urlcolor=blue]{hyperref}
\usepackage{cleveref}

\numberwithin{equation}{section}

\newcommand{\PV}{\mathrm{PV}}
\newcommand{\sgn}{\operatorname{sgn}}
\newcommand{\cW}{\mathcal{W}}
\newcommand{\cT}{\mathcal{T}}
\newcommand{\cP}{\mathcal{P}}
\newcommand{\cV}{\mathcal{V}}
\newcommand{\dd}{\mathrm{d}}
\newcommand{\ii}{\mathrm{i}}

\newcommand{\beq}{\begin{equation}}
\newcommand{\eeq}{\end{equation}}
\newcommand{\nn}{\nonumber}

\title{\bf Scattering off Conformal Wilson Lines\\ in Chern--Simons--Matter Theory}
\author{Maya Assa and Amit Sever\\[6pt]
{\small\it School of Physics and Astronomy, Tel Aviv University, Ramat Aviv 69978, Israel}}
\date{}

\begin{document}
\maketitle

\begin{abstract}
We compute the scattering of a massive scalar off an infinite static Wilson line in large-$N$ Chern--Simons theory coupled to fundamental bosons. The line is in the fundamental representation and is tuned to one of its two conformal fixed points. We resum the planar perturbative series to all orders explicitly. In the singlet channel the result is exactly the Aharonov--Bohm S-matrix with flux equal to the 't Hooft coupling $\lambda$, including the anomalous forward term $\cos(\pi\lambda)\,\delta(\theta)$ characteristic of anyonic scattering. To our surprise, this amplitude receives no relativistic corrections. Namely, it depends only on the scattering angle, but is independent of the energy in units of the mass.
\end{abstract}

\newpage
\tableofcontents
\newpage

\section{Introduction}
\label{sec:intro}

Chern--Simons (CS) theories coupled to matter in the fundamental representation are among the best understood interacting quantum field theories in three dimensions. In the 't Hooft limit a great deal of progress has been made in computing their observables at finite coupling~\cite{Giombi:2011kc,Aharony:2011jz}. They realize the conjectured bosonization dualities~\cite{Aharony:2012nh,Maldacena:2012sf,Aharony:2015mjs,Hsin:2016blu}, and their elementary quanta are anyons: a fundamental particle carries a Chern--Simons flux, and exchanging two of them produces an Aharonov--Bohm (AB) phase~\cite{Aharonov:1959fk,Leinaas:1977fm,Wilczek:1982wy}.

The anyonic nature of the quanta is most directly visible in their S-matrix. The $2\to2$ S-matrices of large-$N$ CS-matter theories were computed in~\cite{Jain:2014nza} to all orders in the 't Hooft coupling $\lambda$. They were found to be relativistic generalizations of AB scattering with two unusual structural features. In the anyonic (singlet) channel the identity piece of the S-matrix is multiplied by $\cos(\pi\lambda)$, so that $S\neq 1+\ii\cT$ with analytic $\cT$, and crossing symmetry is modified. In~\cite{Jain:2014nza} these features were not obtained from a complete first-principles computation. The direct computation was performed in a restricted kinematic configuration and then covariantized, and the singlet channel, including its forward term, was obtained from a conjectured modified crossing rule, fixed by unitarity and by matching to non-relativistic AB scattering. The singlet channel was later computed directly in the fermionic theory, using the light-cone Hamiltonian~\cite{Gabai:2022snc}. The result agrees with the conjecture after a finite renormalization of the coupling; see the comment at the end of \cref{subsec:resummation}. A physical explanation of the structure in terms of the topological field theory that governs the infrared, together with a conjectured extension to finite $N$ and $k$, was given in~\cite{Mehta:2022lgq}; see also~\cite{Inbasekar:2015tsa}.

A complementary handle on the same physics is provided by line operators. Conformal mesonic line operators in CS-matter theories were classified at finite 't Hooft coupling in~\cite{Gabai:2022vri,Gabai:2022mya}. In the bosonic theory, the Wilson line must be dressed by the adjoint bilinear $\phi\phi^\dagger$, whose coefficient runs; it has two fixed points, one stable and one unstable. The line creation operators on which these lines end carry anomalous transverse spin $\pm\lambda/2$, which makes the fractional statistics manifest. An infinite straight timelike Wilson line is the worldline of an infinitely heavy fundamental anyon. Scattering a dynamical quantum off it is therefore the simplest anyonic scattering problem: it is a one-body problem, with no center-of-mass kinematics and no crossing.

In this paper we solve this problem exactly in the planar limit. We compute the S-matrix of a scalar of mass $m$ and energy $E$ scattering off the static line in the bosonic theory, at either conformal fixed point, by resumming planar perturbation theory to all orders. The computation makes no assumption about the kinematics or about the form of the answer.

One might expect the result to be AB scattering for topological reasons, so it is worth stating what topology does and does not fix. The far-field monodromy of the probe around the line is fixed by the infrared topological field theory. In the planar singlet channel it is $e^{2\pi\ii\cdot2h_F}=e^{2\pi\ii\lambda}$, where $h_F=\lambda/2$ is the planar limit of the conformal weight of the fundamental representation. It determines the phase shifts at large angular momentum modulo integers, and with them the $\cot(\theta/2)$ singularity and, if the anyonic structure of~\cite{Jain:2014nza,Mehta:2022lgq} holds, the coefficient of the forward term. It does \emph{not} fix the low partial waves. These depend on the boundary condition at the line, i.e.\ on the coefficient of the adjoint bilinear. In the non-relativistic problem this is the familiar self-adjoint-extension ambiguity, equivalently a contact interaction~\cite{Amelino-Camelia:1994xrl,Bergman:1993kq,Bak:1994dj}. Additionally, it does \emph{not} fix the dependence on $E/m$. The probe is relativistic and $m$ is a scale; nothing obvious protects the amplitude from depending on $E/m$. In relativistic CS-scalar $2\to2$ scattering the critical AB form holds only at leading non-relativistic order, with genuine corrections at order $p^2/m^2$ in the momentum $p$ of the particles~\cite{Gomes:1996rr}.

\paragraph{Summary of results.}
In the singlet channel, the S-matrix is exactly the AB S-matrix with flux equal to the 't Hooft coupling $\lambda$. The amplitude is independent of $E/m$, a property that relies on the line being tuned to a conformal point. We give a heuristic explanation for this independence in \cref{sec:discussion}. Scattering at the two fixed points gives the same cross section, with the stable one realizing the regular AB boundary condition and the unstable one the singular one.

\paragraph{Organization.}
\Cref{sec:results,sec:discussion} are self-contained and present the results, their interpretation, and open directions; readers not interested in the derivation may stop there. \Cref{sec:ladder,sec:checks} contain the computation. Technical details and a review of AB scattering are collected in the appendices.

\section{Setup and Results}
\label{sec:results}

\subsection{Setup}

We consider $SU(N)_k$ Chern--Simons theory coupled to a fundamental scalar $\phi$, in the planar limit $N\to\infty$ with $\lambda=N/k\in[-1,1]$ fixed.\footnote{Here $k$ is the renormalized level, which arises, for instance, when the theory is regularized by dimensional reduction. In this convention $|\lambda|\le1$.} We work throughout in Lorentzian signature, with the conventions
\beq
\eta_{\mu\nu}=\operatorname{diag}(-,+,+)\,,\qquad\epsilon^{012}=+1\,.
\eeq
We also parametrize the two-dimensional Euclidean plane in the $x^1$, $x^2$ directions using complex coordinates $z=(x^1+\ii x^2)/\sqrt2$ and $\bar z=(x^1-\ii x^2)/\sqrt2$. The corresponding flat metric is
\begin{equation}\label{eq:Lconventions}
\dd s^2=-(\dd x^0)^2+(\dd x^1)^2+(\dd x^2)^2
=2\,\dd z\dd\bar z -\dd t^2\,,
\end{equation}
where $t=x^0$. 
The Lagrangian is
\begin{equation}\label{eq:LagrangianL}
\mathcal L_L=-\frac{k}{4\pi}\epsilon^{\mu\nu\rho}
\operatorname{tr}\Big(A_\mu\partial_\nu A_\rho
-\frac{2\ii}{3}A_\mu A_\nu A_\rho\Big)
-D_\mu\phi^\dagger D^\mu\phi-m_b^2\phi^\dagger\phi-\frac{\lambda_4}{2N}(\phi^\dagger\phi)^2
-\frac{\lambda_6}{N^2}(\phi^\dagger\phi)^3\,,
\end{equation}
where $D_\mu\phi=\partial_\mu\phi-\ii A_\mu\phi$ and $\lambda_4$, $\lambda_6$ are positive.

In the planar limit and for the defect scattering that we study here, $\lambda_6$ and $\lambda_4$ only contribute to the scalar self-energy and can be absorbed in a shift in the mass counter-term. Hence, we shall not take them into account explicitly in the following. It follows that our results apply equally for different boson theories that differ by the values of $\lambda_6$ and $\lambda_4$. We denote the physical mass of the scalar by $m$.

We are interested in defects in the fundamental representation that do not introduce a new scale to the scattering (other than $m$). These defects have been classified in \cite{Gabai:2022vri,Gabai:2022mya} and are given by\footnote{The analysis in \cite{Gabai:2022vri,Gabai:2022mya} is done in Euclidean signature, where the line operator reads $\cP\exp\big[\ii\int(A\cdot\dd x+\ii\alpha\frac{2\pi}{k}\phi\phi^\dagger|\dd x|)\big]$. Here we analytically continue it to Lorentzian signature, $\tau=\ii t$, for a straight line along the time direction.}
\begin{equation}\label{eq:line}
\cW^\alpha=\cP\exp\Big[\ii\int\limits_{-\infty}^{\infty}\dd t\,\Big(A_0-\alpha\,\frac{2\pi}{k}\,\phi\phi^\dagger\Big)\Big]\,,\qquad \alpha=\pm1\,.
\end{equation}
The line is located at the origin in space and extends in the time direction. We choose the path orientation from the past to the future. The values $\alpha=\pm1$ are the two fixed points of the defect coupling. For $\lambda>0$ the line with $\alpha=+1$ is stable and the one with $\alpha=-1$ has a single relevant deformation; parity maps $(\lambda,\alpha)\to(-\lambda,-\alpha)$. In the massive theory these are still the values at which the defect coupling does not run and the line introduces no scale beyond $m$.

The incoming and outgoing scalar states are labeled by their on-shell momenta, $p^\mu=(E,\vec p)$ and $p'^\mu=(E',\vec p\,')$, with $E=\sqrt{\vec p^{\,2}+m^2}$ and $E'=\sqrt{\vec p\,'^{\,2}+m^2}$, and by a color index in the fundamental representation for a particle or the antifundamental representation for an antiparticle. The defect also carries open color indices: $(\cW^\alpha)^i{}_j$ has a fundamental index $i$ at future infinity and an antifundamental index $j$ at past infinity.

\begin{figure}[t]
\centering
\begin{tikzpicture}[scale=1.25,x={(1cm,0cm)},y={(0.55cm,0.4cm)},z={(0cm,1cm)}]
\def\zp{-2.5}
\def\th{60}
\def\R{1.5}
\def\T{2.1}
\draw[thick] (0,0,\zp-1.05)--(0,0,\zp-0.6);
\filldraw[fill=gray!12,draw=gray!60] (-2.4,-1.5,\zp)--(2.4,-1.5,\zp)--(2.4,2.3,\zp)--(-2.4,2.3,\zp)--cycle;
\draw[thick,densely dotted] (0,0,\zp-0.6)--(0,0,\zp);
\draw[->,gray] (-2.1,-1.2,\zp)--(-1.5,-1.2,\zp) node[right,black] {\small$x^1$};
\draw[->,gray] (-2.1,-1.2,\zp)--(-2.1,-0.6,\zp) node[right,black] {\small$x^2$};
\draw[->,gray] (-2.1,-1.2,\zp)--(-2.1,-1.2,\zp+0.6) node[above,black] {\small$t$};
\draw[gray,densely dotted] (-\R,0,-\T)--(-\R,0,\zp);
\draw[gray,densely dotted] ({\R*cos(\th)},{\R*sin(\th)},\T)--({\R*cos(\th)},{\R*sin(\th)},\zp);
\draw[gray,densely dotted] (0,0,\zp)--(1.8,0,\zp);
\draw[gray,->] (-\R,0,\zp)--(-0.45*\R,0,\zp);
\draw[gray] (-0.45*\R,0,\zp)--(0,0,\zp);
\draw[gray,->] (0,0,\zp)--({0.7*\R*cos(\th)},{0.7*\R*sin(\th)},\zp);
\draw[gray] ({0.7*\R*cos(\th)},{0.7*\R*sin(\th)},\zp)--({\R*cos(\th)},{\R*sin(\th)},\zp);
\draw[->] plot[domain=0:\th-4,samples=30] ({0.65*cos(\x)},{0.65*sin(\x)},\zp);
\node at ({0.95*cos(\th/2-8)},{0.95*sin(\th/2-8)},\zp) {$\theta$};
\node[below] at (-0.55*\R,0,\zp) {$\vec p$};
\node[above left] at ({0.8*\R*cos(\th)},{0.8*\R*sin(\th)},\zp) {$\vec p\,'$};
\fill (0,0,\zp) circle (0.04);
\draw[thick] (0,0,\zp)--(0,0,-0.4);
\draw[thick,dashed,->] (-\R,0,-\T)--(-0.55*\R,0,-0.55*\T);
\draw[thick,dashed] (-0.55*\R,0,-0.55*\T)--(0,0,0);
\draw[thick,dashed,->] (0,0,0)--({0.65*\R*cos(\th)},{0.65*\R*sin(\th)},0.65*\T);
\draw[thick,dashed] ({0.65*\R*cos(\th)},{0.65*\R*sin(\th)},0.65*\T)--({\R*cos(\th)},{\R*sin(\th)},\T);
\filldraw[fill=white,draw=black] (0,0,0) ellipse [x radius=0.27cm,y radius=0.55cm];
\fill[pattern=north east lines] (0,0,0) ellipse [x radius=0.27cm,y radius=0.55cm];
\draw[thick,->] (0,0,0.55)--(0,0,1.5);
\draw[thick] (0,0,1.5)--(0,0,2.9);
\node[right] at (0,0,2.75) {$\cW^\alpha$};
\end{tikzpicture}
\caption{The scattering setup. The static Wilson line $\cW^\alpha$ (solid) sits at the origin of the spatial plane and extends in the time direction. The scalar (dashed) interacts with the line over an extended period of time, represented by the blob. The scattering angle $\theta$ is the angle between the incoming and outgoing spatial momenta, $\vec p$ and $\vec p\,'$, which are shown on the spatial plane.}
\label{fig:setup}
\end{figure}
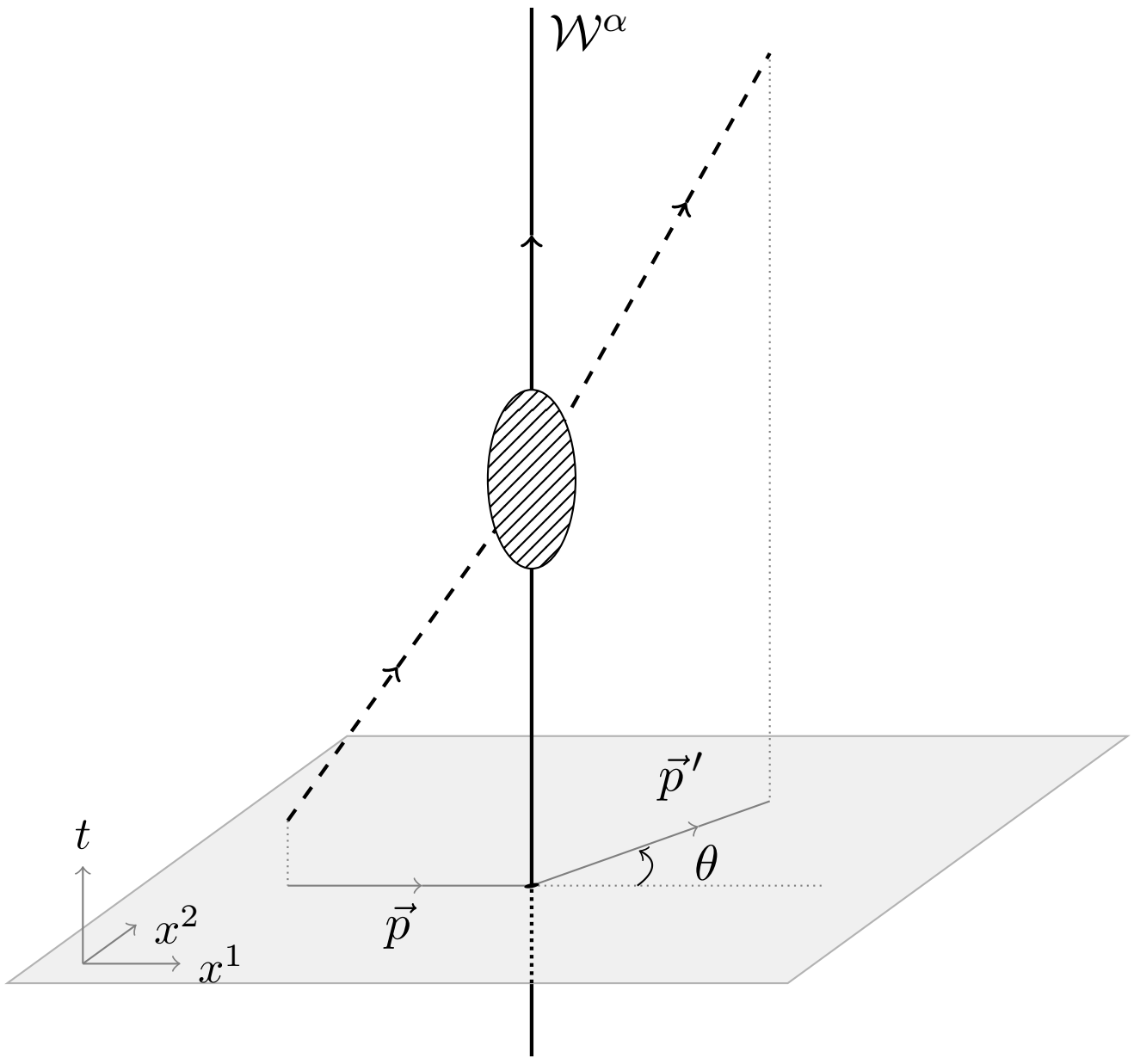

We study the $1\to1$ S-matrix in the presence of this defect, with one incoming and one outgoing scalar while the line defect is static. For a fixed particle or antiparticle sector, let $a$ and $b$ label the incoming and outgoing probe colors that can be either fundamental or anti-fundamental indices. The full matrix element is
\begin{equation}\label{eq:fullSdef}
\mathbb S^{\,i}{}_{j;ba}(p',p)
={}_{\rm out}\!\langle p',b|\,(\cW^\alpha)^i{}_j\,|p,a\rangle_{\rm in}\,.
\end{equation}
It acts on the tensor product of the probe and source color spaces. 

The color channels are the same as in the $2\to2$ scattering problem of~\cite{Jain:2014nza}. A fundamental probe and a fundamental source decompose into the two-index symmetric and antisymmetric representations, while a fundamental and an antifundamental decompose into the singlet and adjoint
\begin{equation}
F\otimes F=\mathrm{Sym}^2 F\oplus\wedge^2 F\,,
\qquad F\otimes\bar F=\mathbf 1\oplus\mathrm{adj}\,.
\end{equation}
Reversing the orientation of the source line interchanges its representation with its conjugate, so both decompositions have a natural interpretation in the defect problem. In the planar limit, only the singlet channel retains a nontrivial anyonic phase as the particle circles around the defect. This statistical phase is equal to $2\pi\lambda$, whereas those of the symmetric, antisymmetric and adjoint channels vanish as $N\to\infty$. We therefore restrict attention to the singlet channel throughout the paper.

After projecting the scattering matrix in (\ref{eq:fullSdef}) onto the singlet channel, we suppress the color labels. Although the static defect can absorb spatial momentum, time-translation invariance requires $E'=E$. We write $|\vec p\,'|=|\vec p|=p>0$ and define the scattering angle by $\vec p\cdot\vec p\,'=p^2\cos\theta$, with $\theta$ measured counterclockwise from $\vec p$ to $\vec p\,'$ in the transverse plane; see \cref{fig:setup}. With the relativistic normalization
\begin{equation}
\langle p'|p\rangle=2E(2\pi)^2\delta^2(\vec p\,'-\vec p)
=2\pi\delta(E'-E)\,4\pi\delta(\theta)\,,
\end{equation}
we define the reduced angular S-matrix and amplitude by
\begin{align}\label{eq:Sdef}
\langle p'|S|p\rangle=&\,2\pi\delta(E'-E)\,2S(\theta,E/m;\lambda)\,,\\
S(\theta,E/m)=&\,2\pi\delta(\theta)+\frac{\ii}{2}T(\theta,E/m;\lambda)
=\sum_{\ell\in\mathbb Z}S_\ell(E/m;\lambda)e^{\ii\ell\theta}\,.\nn
\end{align}
Here and below $\delta(\theta)$ is the periodic delta function on the circle. In partial waves, elastic unitarity is simply $|S_\ell|=1$.

\subsection{The Planar S-matrix}

Our result is
\beq\label{eq:mainSl}
\boxed{S_0=e^{-\ii\pi\lambda\alpha}\,,\qquad S_{\ell\ne0}=e^{-\ii\pi\lambda\,\sgn(\ell)}\,.}
\eeq
Equivalently, in angle space,
\begin{equation}\label{eq:mainS}
\boxed{\quad S(\theta)=2\pi\cos(\pi\lambda)\,\delta(\theta)
+\sin(\pi\lambda)\Big[\PV\cot\frac\theta2-\ii\alpha\Big]\,.\quad}
\end{equation}
These expressions hold at either fixed point, $\alpha=\pm1$, and at arbitrary positive probe energy. In particular, the reduced amplitude has no dependence on $E/m$.

For the stable line, $\alpha=\sgn\lambda$, the result is the non-relativistic Aharonov--Bohm S-matrix with the regular boundary condition at the flux line; see \cref{app:AB}. For $\theta\neq0$, the differential cross section is
\begin{equation}
\frac{\dd\sigma}{\dd\theta}
=\frac{\sin^2(\pi\lambda)}{2\pi p\,\sin^2(\theta/2)}\,,
\end{equation}
where the factor $1/p$ is the usual kinematic factor for scattering in two spatial dimensions. 

The forward term in (\ref{eq:mainS}) is part of the direct perturbative result. Even orders in $\lambda$ are supported at $\theta=0$; their sum changes the coefficient of the identity kernel from $2\pi$ to $2\pi\cos(\pi\lambda)$. Odd orders sum to the principal-value and constant terms. Thus the computation produces the anyonic forward structure discussed in~\cite{Jain:2014nza,Mehta:2022lgq}, via a direct computation.

In the limit $|\lambda|\to1$, all partial waves approach $S_\ell=-1$. The angular scattering away from the forward direction vanishes, while the S-matrix retains an overall phase. This limiting behavior is compatible with the free-fermion endpoint of the bosonization map~\cite{Aharony:2012nh,Gabai:2022vri}.

Note that the two fixed points $\alpha=\pm1$ differ only in the $s$-wave in (\ref{eq:mainSl}). The differential cross sections are therefore equal. Away from these points, loop integrals have logarithmic-type divergence in the $s$-wave that renormalizes the defect coupling, and the amplitude depends on $E/\mu$ and $m/\mu$, where $\mu$ is the renormalization scale. We discuss this perturbative departure from the fixed points in \cref{subsec:RG}.

\section{Discussion}
\label{sec:discussion}

The most surprising feature of our result is that the amplitude does not depend on $E/m$. The probe is relativistic and its mass is a scale in the problem, so there is no a priori reason for the non-relativistic AB result to be exact. Having the line at a conformal fixed point ensures that it does not introduce another scale, but this by itself does not forbid a dependence on $E/m$. The anyonic phase that the probe acquires when it circles the line at large distance does not fix the energy dependence either.

Our computation does suggest a heuristic explanation. In the planar limit, and in the light-cone gauge that we use, the interactions of the probe with the line are instantaneous. Because the line cannot point back in time, the probe always propagates forward in time between them. The number of particles is then conserved, as in the non-relativistic limit, and the only relativistic effect that is left is the dispersion relation of the probe. In addition, at the fixed points of the line the intermediate states are forced onto the energy shell, where the form of the dispersion relation plays no role. This is to be contrasted with the $2\to2$ scattering of~\cite{Jain:2014nza}, where the amplitude does depend on the energy.

The conformal line operators also have a description in the dual fermionic theory~\cite{Gabai:2022vri,Gabai:2022mya}. Computing the scattering of a fermion off these lines directly and comparing with our result would be a new test of the bosonization duality. Other natural extensions are to lines in other representations, and to the flow between the two fixed points that is triggered by the relevant deformation of the unstable line~\cite{Aharony:2022ntz,Aharony:2023amq}.

Finally, our computation is restricted to the planar limit. At finite $N$ the result differs for different boson theories. The relevant question is then whether the amplitude is still independent of $E/m$ at conformal fixed points, where the mass is the only scale. We leave this question for future work.

\section{Derivation of the S-matrix}
\label{sec:ladder}

\subsection{Scattering setup and Feynman rules}
\label{subsec:setup}

We now turn to the computation of the amplitude $T(\theta,E/m)$ in (\ref{eq:Sdef}). We use the light-cone gauge, $A_{\bar z}\propto A_1+\ii A_2=0$. In this gauge, the gauge propagator does not receive corrections at leading order in the large $N$ limit. It is given by
\begin{equation}
\langle\mathrm T\{A^I_\mu(p)A^J_\nu(q)\}\rangle
=(2\pi)^3\delta^3(p+q)\delta^{IJ}G_{\mu\nu}(p)\,,
\qquad G_{0+}(p)=-G_{+0}(p)=-\frac{4\pi\ii}{k}\frac1{p^+}\,,
\end{equation}
with the transverse gauge-pole ‘Feynman’ prescription
\begin{equation}\label{eq:gaugeprescription}
\left.\frac1{p^+}\right|_{\eta}
=\frac{p^-}{p^+p^--\ii\eta}\,,\qquad\eta\to0^+\,.
\end{equation}
Here $p^\pm=(p^1\pm\ii p^2)/\sqrt2$ are the components of the spatial momentum along $z$ and $\bar z$, and $\eta>0$ is the \(i0\) prescription in the transverse gauge denominator, see \cite{Jain:2014nza} for further discussion. We use the same $\eta$ in the scalar propagator below, and take $\eta\to0^+$ at the end of the computation. In \cref{subsec:abelian} we check this prescription against the exact solution of the abelian problem. 

We work in the directed point-splitting regularization of~\cite{Gabai:2022mya}. In this scheme, the regulator only enters in the free scalar propagator
\begin{equation}\label{deformedprop}
\langle\mathrm T\{\phi^\dagger_i(p)\phi^j(q)\}\rangle^{\mathrm{free}}_{\varepsilon}
=(2\pi)^3\delta^3(p+q)\,
\frac{-\ii\delta_i^j}{p^2+m_b^2-\ii\eta}\,e^{-\ii\varepsilon p^0}\,,
\end{equation}
where $\varepsilon>0$.

The exact massive scalar propagator was evaluated in section 8 of~\cite{Gabai:2022mya}, so we will not repeat the derivation here.\footnote{The derivation in section 8 of~\cite{Gabai:2022mya} is done in Euclidean spacetime. One arrives at (\ref{deformedprop}) after analytical continuation to Lorentzian signature.} The only difference from (\ref{deformedprop}) is that the bare mass $m_b$ is replaced by the physical mass that we denote by $m$, without a subscript
\begin{equation}\label{deformedpropexact}
\langle\mathrm T\{\phi^\dagger_i(p)\phi^j(q)\}\rangle^{\mathrm{exact}}_{\varepsilon}
=(2\pi)^3\delta^3(p+q)\,
\frac{-\ii\delta_i^j}{p^2+m^2-\ii\eta}\,e^{-\ii\varepsilon p^0}\,.
\end{equation}

After subtracting the disconnected contribution, the matrix element of the transition operator is
\begin{equation}
\langle p'|\cT|p\rangle=2\pi\delta(E'-E)\,T(\theta,E/m)\,,
\end{equation}
consistent with \cref{eq:Sdef}. We organize the perturbative expansion of the connected diagrams as
\begin{equation}
T=\sum_{L\ge1}T^{(L)}\,,\qquad T^{(L)}\propto \lambda^L\, .
\end{equation}

\begin{figure}[t]
\centering
\begin{tikzpicture}[scale=1.1]
\draw[thick] (-0.5,0)--(7.5,0);
\draw[dashed,->] (-0.5,1.6)--(0.7,1.6);
\draw[dashed] (0.7,1.6)--(1,1.6);
\draw[dashed,->] (1,1.6)--(2.2,1.6);
\draw[dashed] (2.2,1.6)--(3,1.6);
\draw[dashed,->] (5,1.6)--(5.7,1.6);
\draw[dashed] (5.7,1.6)--(6,1.6);
\draw[dashed,->] (6,1.6)--(7.2,1.6);
\node at (4,1.6) {$\cdots$};
\node at (4.5,-0.35) {$\cdots$};
\foreach \x/\t in {1/t_1,3/t_2,6/t_L}{
 \draw[blue,thick] (\x,0)--(\x,1.6);
 \fill[blue] (\x,1.6) circle (0.09);
 \draw[fill=white] (\x,0) circle (0.09);
 \node[below] at (\x,-0.1) {$\t$};}
\node[above] at (0,1.6) {$p$};
\node[above] at (2,1.6) {$k_1$};
\node[above] at (5.4,1.6) {$k_{L-1}$};
\node[above] at (7,1.6) {$p'$};
\node[left,blue] at (1,0.8) {$V_\alpha$};
\end{tikzpicture}
\caption{The $L$-insertion planar ladder. The solid line is the static Wilson line, with path-ordered insertion times $t_1<\cdots<t_L$, and the dashed line is the scalar. Each blue rung represents the effective vertex $V_\alpha$ in \cref{eq:vertex}, which combines an instantaneous gauge-boson exchange with an insertion of the bilinear $\phi\phi^\dagger$ on the line.}
\label{fig:ladder}
\end{figure}
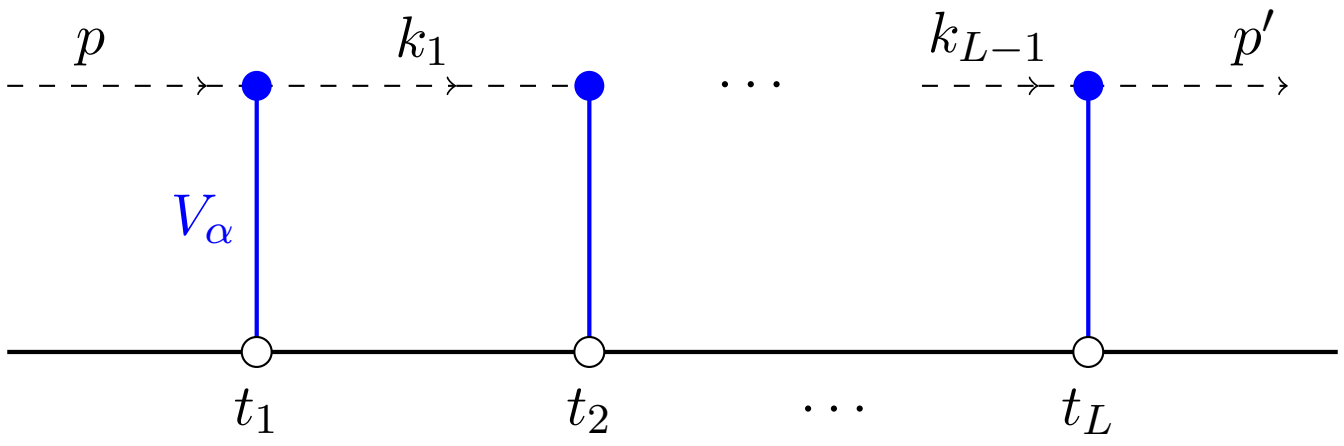

\subsection{Ladder diagrams and energy denominators}
\label{subsec:ordered}

In the light-cone gauge the cubic gauge interaction is absent, and the gauge propagator is independent of $p^0$, so that gauge exchange is instantaneous in time. In the planar limit, the diagrams that contribute to the singlet channel are then the ladder diagrams of \cref{fig:ladder}, in which the scalar interacts with the line at the path-ordered times $t_1<\dots<t_L$~\cite{Gabai:2022mya}. At each of these times, the exchange of a gauge boson between the line and the scalar combines with the insertion of the bilinear in \cref{eq:line} into the effective vertex
\begin{equation}\label{eq:vertex}
V_\alpha(\vec k,\vec k')=\alpha+\frac{(k+k')^+}{(k-k')^+}
=\alpha+\frac{(k+k')^+(k-k')^-}{(k-k')^+(k-k')^--\ii\eta}\,,
\end{equation}
where $\vec k$ and $\vec k'$ are the spatial momenta of the scalar before and after the insertion, and in the second step we have used the prescription \cref{eq:gaugeprescription}. The vertex depends only on the spatial momenta, through $k^\pm=|\vec k|\,e^{\pm\ii\theta_k}/\sqrt2$. The scalar also has a seagull vertex, which in this gauge is quadratic in $A_0$. Since the line couples only to $A_0$, and the propagator between two $A_0$'s vanishes, a gauge boson that is emitted from the line cannot end on this vertex. The seagull vertex therefore contributes only to the self-energy of the scalar. All the corrections to the propagation of the scalar between two insertions are accounted for by the exact propagator \cref{deformedpropexact}.

Each insertion comes with a factor of $-2\pi\ii\lambda\,V_\alpha$. The contribution of the diagram with $L$ insertions to the transition matrix element is therefore
\begin{equation}\label{eq:ladderL}
\begin{aligned}
\ii\,\langle p'|\cT|p\rangle^{(L)}=(-2\pi\ii\lambda)^L\!\!\!\int\limits_{t_1<\dots<t_L}\!\!\prod_{j=1}^{L}\dd t_j\;&e^{\ii E't_L-\ii Et_1}
\int\prod_{j=1}^{L-1}\frac{\dd^3k_j}{(2\pi)^3}\,
\frac{-\ii\,e^{-\ii k_j^0(t_{j+1}-t_j+\varepsilon)}}{k_j^2+m^2-\ii\eta}\\
&\times\prod_{j=1}^{L}V_\alpha(\vec k_{j-1},\vec k_j)\,,
\qquad\quad \vec k_0\equiv\vec p\,,\quad \vec k_L\equiv\vec p\,'\,.
\end{aligned}
\end{equation}
Because the vertices do not depend on the frequencies, the integrals over $k_j^0$ can be done first. Since $t_{j+1}-t_j+\varepsilon>0$, the contour is closed in the lower half plane and picks the pole at $k^0=E_k-\ii\eta/(2E_k)$, with $E_k=\sqrt{\vec k^{\,2}+m^2}$. To leading order in $\eta$,
\begin{equation}\label{eq:frequencyL}
\int\frac{\dd k^0}{2\pi}\,
\frac{-\ii\,e^{-\ii k^0(t+\varepsilon)}}{k^2+m^2-\ii\eta}
=\frac{e^{-\ii E_k(t+\varepsilon)}}{2E_k}\,e^{-\frac{\eta}{2E_k}(t+\varepsilon)}\,,\qquad t+\varepsilon>0\,.
\end{equation}
Hence, between two consecutive insertions the scalar propagates forward in time, with positive energy. This is a consequence of planarity together with the path ordering along the line. It is the reason that, at leading order in the large $N$ limit, the problem reduces to that of a single particle, with no pair creation in the intermediate states.

Next, we integrate over the insertion times. The integral over the overall time translation gives $2\pi\delta(E'-E)$, while the integral over each of the $L-1$ time gaps gives an energy denominator
\begin{equation}\label{eq:GE}
\int\limits_0^\infty\dd t\,e^{\ii Et}\,\frac{e^{-\ii E_k(t+\varepsilon)}}{2E_k}\,e^{-\frac{\eta}{2E_k}(t+\varepsilon)}
=-\ii\,e^{-\ii\varepsilon E_k}\,G_E(k)\,,\qquad
G_E(k)\equiv\frac{1}{2E_k\,(E_k-E)-\ii\eta}\,.
\end{equation}
Combining the factors of $\ii$ and stripping off $2\pi\delta(E'-E)$, we arrive at
\begin{equation}\label{eq:OFPT}
T^{(L)}=(-2\pi\lambda)^L
\int\prod_{j=1}^{L-1}\left[\frac{\dd^2k_j}{(2\pi)^2}\,G_E(k_j)\right]
\prod_{j=1}^{L}V_\alpha(\vec k_{j-1},\vec k_j)\,.
\end{equation}
This is the Born series of a one-body problem, in which $-2\pi\lambda V_\alpha$ plays the role of the potential and $G_E$ is the relativistic resolvent. The mass and the energy enter only through $G_E$.

Each internal segment in \cref{eq:OFPT} also carries the point-splitting phase $e^{-\ii\varepsilon E_{k_j}}$. At the fixed points $\alpha=\pm1$ we will find that the integrals are supported in an infinitesimal neighborhood of the energy shell $E_{k_j}=E$. There, these phases reduce to an overall factor of $e^{-\ii(L-1)\varepsilon E}$, which goes to one as $\varepsilon\to0$. We therefore drop them until \cref{subsec:RG}, where they regulate an ultraviolet divergence that is present away from the fixed points.

\subsection{One insertion and partial waves}
\label{subsec:born}

At one insertion there is no integration and \cref{eq:OFPT} reads $T^{(1)}=-2\pi\lambda\,V_\alpha(\vec p,\vec p\,')$. For $|\vec p\,'|=|\vec p|$ and with $\theta=\theta_{p'}-\theta_p$, the vertex becomes
\begin{equation}\label{eq:Vonshell}
V_\alpha(\theta)=\lim_{\eta\to0^+}
\left[\alpha+\frac{\ii\sin\theta}{1-\cos\theta-\ii\hat\eta/2}\right]
=\alpha+\ii\,\PV\cot\frac\theta2\,,
\end{equation}
where $\hat\eta\equiv2\eta/p^2$. The gauge prescription \cref{eq:gaugeprescription} results in a principal value, with no delta function at $\theta=0$ due to the sine function in the numerator; see \cref{app:distributions}. Therefore,
\begin{equation}\label{eq:T1}
T^{(1)}(\theta)=-2\pi\lambda\Big[\alpha+\ii\,\PV\cot\frac\theta2\Big]\,.
\end{equation}

It will be useful to decompose functions of the angle into partial waves, $f(\theta)=\sum_{\ell\in\mathbb Z}f_\ell\,e^{\ii\ell\theta}$, as in \cref{eq:Sdef}. For the on-shell vertex we have (see \cref{app:distributions})
\begin{equation}\label{eq:vl}
V_\alpha(\theta)=\sum_{\ell\in\mathbb Z}v_\ell\,e^{\ii\ell\theta}\,,\qquad
v_\ell=\begin{cases}\sgn(\ell)\,,&\ell\neq0\,,\\ \alpha\,,&\ell=0\,.\end{cases}
\end{equation}
Correspondingly, the convolution on the circle,
\begin{equation}\label{eq:convolution}
(A\star B)(\theta)\equiv\int\limits_0^{2\pi}\frac{\dd\theta'}{2\pi}\,
A(\theta')\,B(\theta-\theta')\,,\qquad (A\star B)_\ell=A_\ell\,B_\ell\,,
\end{equation}
of two on-shell vertices is
\begin{equation}\label{eq:Vconvolution}
(V_\alpha\star V_\alpha)(\theta)=\alpha^2-1+2\pi\delta(\theta)\,.
\end{equation}
At the fixed points, $\alpha^2=1$, the on-shell vertex squares to the identity. This property is what separates the perturbative series into even orders, which are supported in the forward direction, and odd orders, which are proportional to $V_\alpha(\theta)$.

Away from the energy shell, the same decomposition of the vertex \cref{eq:vertex} with $\eta\to0$ reads
\begin{equation}\label{eq:Voffshell}
V_\alpha(\vec k,\vec k')=\sum_{\ell\in\mathbb Z}V_{\alpha,\ell}(q,q')\,e^{\ii\ell(\theta_{k'}-\theta_k)}\,,\qquad
V_{\alpha,\ell}(q,q')=
\begin{cases}
\ \ 2\,(q'/q)^{\ell}\;\Theta(q-q')\,,&\ell\ge1\,,\\[2pt]
\ \ \alpha+\sgn(q-q')\,,&\ell=0\,,\\[2pt]
-2\,(q/q')^{|\ell|}\,\Theta(q'-q)\,,&\ell\le-1\,,
\end{cases}
\end{equation}
where $q=|\vec k|$ and $q'=|\vec k'|$. This follows from expanding $(1+w)/(1-w)$, with $w=k'^+/k^+$, in a geometric series in $w$ for $|w|<1$ and in $1/w$ for $|w|>1$. At $q=q'$ the regulated vertex takes the average of the two sides, in agreement with \cref{eq:vl}.

\subsection{Collapse onto the energy shell}
\label{subsec:collapse}

Consider now two insertions,
\begin{equation}\label{eq:T2start}
T^{(2)}(\theta)=(2\pi\lambda)^2\int\limits_0^\infty\frac{q\,\dd q}{2\pi}\,G_E(q)
\int\limits_0^{2\pi}\frac{\dd\theta_k}{2\pi}\,
V_\alpha(\vec p,\vec k)\,V_\alpha(\vec k,\vec p\,')\,,\qquad q=|\vec k|\,.
\end{equation}
For $q$ different from the magnitudes of the external momenta, the angular integral can be performed at $\eta=0$. Using the elementary angular integrals of~\cite{Jain:2014nza,Gabai:2022mya}, or equivalently \cref{eq:Voffshell}, one finds for general external momenta
\begin{equation}\label{eq:Ifull}
\begin{aligned}
\int\limits_0^{2\pi}\frac{\dd\theta_k}{2\pi}\,
V_\alpha(\vec p,\vec k)\,V_\alpha(\vec k,\vec p\,')
={}&\alpha^2-1
+2\alpha\big[\Theta(q-|\vec p\,'|)-\Theta(q-|\vec p|)\big]\\
&+2\,\frac{(p+p')^+}{(p-p')^+}\,
\big[\Theta(|\vec p|-q)-\Theta(|\vec p\,'|-q)\big]\,.
\end{aligned}
\end{equation}
In elastic kinematics, $|\vec p\,'|=|\vec p|=p$, the differences of step functions vanish for any $q\ne p$ and we remain with
\begin{equation}\label{eq:offshell}
\int\limits_0^{2\pi}\frac{\dd\theta_k}{2\pi}\,
V_\alpha(\vec p,\vec k)\,V_\alpha(\vec k,\vec p\,')=\alpha^2-1\,,\qquad q\neq p\,.
\end{equation}
At the conformal fixed points, $\alpha=\pm1$, the integrand of the radial integral in \cref{eq:T2start} therefore vanishes at any $q\neq p$.

The partial-wave decomposition \cref{eq:Voffshell} shows that the same happens at any order. For $\alpha=\pm1$, the $s$-wave component of the vertex takes the same form as the components with $\sgn(\ell)=\alpha$, so that for all $\ell$
\begin{equation}\label{eq:triangular}
V_{\alpha,\ell}(q,q')=2v_\ell\left(\frac{\min(q,q')}{\max(q,q')}\right)^{|\ell|}\Theta\big(v_\ell\,(q-q')\big)\,,\qquad \alpha^2=1\,.
\end{equation}
Namely, in a given partial wave the magnitude of the momentum of the scalar can only decrease at each vertex if $v_\ell=+1$, and can only increase if $v_\ell=-1$. Because the first and the last momenta in the ladder have the same magnitude $p$, the product of the $L$ vertices in \cref{eq:OFPT} vanishes unless all the intermediate momenta are on the energy shell, $|\vec k_j|=p$. Away from the fixed points the $s$-wave does not have this property and receives contributions from all intermediate momenta; see \cref{subsec:RG}.

One may be tempted to conclude that at the fixed points all the contributions with $L\ge2$ vanish. In \cref{eq:Ifull}, however, the vanishing difference of step functions multiplies a factor that is singular in the forward direction, and the point at which the integration region has collapsed is precisely where the resolvent $G_E$ has its pole and the step functions are discontinuous. The integral is therefore of the form $0\times\infty$ and has to be evaluated at finite $\eta$. At finite $\eta$, the step functions in \cref{eq:triangular} are smoothed over a window of relative width of order $\sqrt{\hat\eta}$ around the shell, while the pole of $G_E$ is displaced from the shell by a relative amount of order $\hat\eta$ only. For small $\eta$ the pole is therefore much closer to the shell than the width of the window, and we may replace $G_E$ by its boundary value while keeping $\eta$ finite in the vertices. As we now show, the result is finite and non-zero.

\subsection{Near-shell integrals}
\label{subsec:nearshell}

We work in a fixed partial wave. With the resolvent replaced by its boundary value, the radial measure combines with it into
\begin{equation}\label{eq:nearshell}
\frac{q\,\dd q}{2\pi}\,G_E(q)\;\to\;\frac{\dd u}{4\pi\,(u-\ii0)}
=\frac{\dd u}{4\pi}\left[\PV\frac1u+\ii\pi\delta(u)\right]\,,\qquad u\equiv E_q-E\,,
\end{equation}
where we used $q\,\dd q=E_q\,\dd E_q$. Other than taking the boundary value, no approximation has been made here, and the mass and the energy now appear only in the relation between $u$ and $q$. This measure is invariant under a rescaling of $u$. In the neighborhood of the shell that is relevant at the fixed points, we may therefore trade $u_j$ for the dimensionless variables
\begin{equation}\label{eq:xdef}
x_j\equiv\frac{|\vec k_j|}{p}-1\,,\qquad
u_j=E_{k_j}-E=\frac{p^2}{E}\,x_j+O(x_j^2)\,,
\end{equation}
with $j=1,\dots,L-1$ and $x_0=x_L=0$. Near the shell the two are proportional to each other, so that $\dd u_j/(u_j-\ii0)=\dd x_j/(x_j-\ii0)$. In this neighborhood the partial waves of the regulated vertex depend on the two adjacent momenta only through the difference of their radial variables. Explicitly, for fixed $\ell$ and small $\eta$ we find in \cref{app:distributions} that $V_{\alpha,\ell}(q_{j-1},q_j)\to\cV_\ell(x_{j-1}-x_j)$ with
\begin{equation}\label{eq:calV}
\cV_\ell(x)=v_\ell+\frac{x}{\sqrt{x^2-\ii\hat\eta}}\,,\qquad \hat\eta=\frac{2\eta}{p^2}\,.
\end{equation}
This is a smooth version of \cref{eq:triangular}. For $x\ne0$ it approaches $2v_\ell\,\Theta(v_\ell\,x)$ as $\hat\eta\to0$, while at $x=0$ it equals the on-shell value,
\begin{equation}\label{eq:calV0}
\cV_\ell(0)=v_\ell\,.
\end{equation}
The ladder \cref{eq:OFPT} thus reduces to
\begin{equation}\label{eq:radialL}
T^{(L)}_\ell=(-2\pi\lambda)^L
\int\limits_{\mathbb R^{L-1}}
\prod_{j=1}^{L-1}\frac{\dd x_j}{4\pi\,(x_j-\ii0)}\;
\prod_{j=1}^{L}\cV_\ell(x_{j-1}-x_j)\,.
\end{equation}
At $v_\ell^2=1$ and finite $\hat\eta$, the product of vertices decays away from the shell, and we have extended the integration to the full real line. No trace of $m$, $E$ or $p$ is left in \cref{eq:radialL}. This is the technical origin of the absence of relativistic corrections: at the fixed points the integrals localize on the energy shell, where the relativistic resolvent has a universal simple pole.

Note that \cref{eq:calV} holds at fixed $\ell$; it requires $|\ell|\sqrt{\hat\eta}\ll1$. Accordingly, we take $\hat\eta\to0$ in each partial wave first, and sum over the partial waves afterwards, in the sense of distributions in $\theta$.

\paragraph{Two insertions.}
For $L=2$ there is a single radial variable and the product of the two vertices is $\cV_\ell(-x)\,\cV_\ell(x)=-\ii\hat\eta/(x^2-\ii\hat\eta)$, where we used $v_\ell^2=1$. This is an even function of $x$ that equals one at $x=0$ and whose support shrinks to the point $x=0$ as $\hat\eta\to0$. The principal-value part of \cref{eq:nearshell} therefore does not contribute, while the delta function gives $\ii/4$,
\begin{equation}\label{eq:T2l}
T^{(2)}_\ell=(-2\pi\lambda)^2\,\frac{\ii}{4}\,v_\ell^2\,.
\end{equation}
Summing over the partial waves, we find that the two-insertion contribution is a delta function in the forward direction,
\begin{equation}\label{eq:T2}
T^{(2)}(\theta)
=(-2\pi\lambda)^2\,\frac{\ii}{4}\,(V_\alpha\star V_\alpha)(\theta)
=\ii\pi^2\lambda^2\;2\pi\delta(\theta)\,.
\end{equation}
In \cref{app:twoloop} we rederive this result directly in angle space, where the delta function emerges from two poles of the regulated angular integral that pinch the integration contour at $\theta=0$.

\paragraph{Three insertions.}
For $L=3$ there are two radial variables, $x\equiv x_1$ and $y\equiv x_2$, and the integrand of \cref{eq:radialL} contains
\begin{equation}\label{eq:PVdelta2}
\left[\PV\frac1x+\ii\pi\delta(x)\right]
\left[\PV\frac1y+\ii\pi\delta(y)\right]\cV_\ell(-x)\,\cV_\ell(x-y)\,\cV_\ell(y)\,.
\end{equation}
The term with two delta functions sets both intermediate momenta on shell and gives $(\ii/4)^2v_\ell^3$. In the two terms with one delta function, the remaining principal value multiplies an even function, $v_\ell\,\cV_\ell(-y)\cV_\ell(y)$ or $v_\ell\,\cV_\ell(-x)\cV_\ell(x)$, and integrates to zero. In contrast with the case of two insertions, however, the product of the two principal values cannot be discarded. It is a distribution in two variables that contains a contact term at $x=y=0$, as follows from the identity
\begin{equation}\label{eq:PVPV}
\PV\frac1x\,\PV\frac1y
+\PV\frac1x\,\PV\frac1{x-y}
+\PV\frac1y\,\PV\frac1{y-x}
=\pi^2\delta(x)\delta(y)\,,
\end{equation}
which we derive in \cref{app:PV}. The three terms on the left-hand side are mapped into each other by permutations of the three momentum transfers $-x$, $x-y$ and $y$, under which the product of the three vertices in \cref{eq:PVdelta2} is invariant. Their integrals against it are therefore equal, so that each of them equals one third of the contact term. The double principal value thus contributes $\frac{1}{(4\pi)^2}\frac{\pi^2}{3}v_\ell^3=-\frac13(\ii/4)^2v_\ell^3$. Altogether,
\begin{equation}\label{eq:T3}
T^{(3)}_\ell=(-2\pi\lambda)^3\,\frac23\left(\frac{\ii}{4}\right)^2v_\ell^3
\qquad\Rightarrow\qquad
T^{(3)}(\theta)=\frac{(\pi\lambda)^3}{3}\,V_\alpha(\theta)\,.
\end{equation}

\paragraph{Four insertions.}
For $L=4$ there are three radial variables. The term with three delta functions gives $(\ii/4)^3v_\ell^4$. The terms with a single principal value vanish as before. The term with three principal values vanishes because the product of the four vertices is invariant under $(x_1,x_2,x_3)\to(-x_3,-x_2,-x_1)$, while the product of the three principal values is odd. Of the three terms with one delta function and two principal values, the one with $\delta(x_2)$ factorizes into two integrals of the type encountered at $L=2$ and vanishes. In each of the other two, the delta function sets the first or the last intermediate momentum on shell and leaves the double principal-value integral of $L=3$, which is $-1/3$ of the corresponding delta-function term. Thus,
\begin{equation}\label{eq:T4}
T^{(4)}_\ell=(-2\pi\lambda)^4\Big(1-\frac13-\frac13\Big)\left(\frac{\ii}{4}\right)^3v_\ell^4
\qquad\Rightarrow\qquad
T^{(4)}(\theta)=-\frac{\pi^2\lambda^2}{12}\,T^{(2)}(\theta)\,.
\end{equation}
These examples show that keeping only the on-shell delta function of each propagator gives the wrong coefficients, starting at three insertions. We now evaluate \cref{eq:radialL} at any order.

\subsection{All orders}
\label{subsec:allorders}

To evaluate \cref{eq:radialL} for general $L$, we keep the complete boundary value $1/(x_j-\ii0)$ of every propagator and Fourier transform each vertex with respect to its radial argument,
\begin{equation}\label{eq:FTvertex}
\cV_\ell(x)=\int\limits_{\mathbb R}\dd\xi\;e^{\ii x\xi}\,\widetilde\cV_\ell(\xi)\,.
\end{equation}
Here some care is needed. The vertex \cref{eq:calV} does not decay at large $|x|$; on the side where $v_\ell\,x>0$ it approaches the constant $2v_\ell$. Its Fourier transform is therefore not a function but a distribution, with a delta function and a principal value at $\xi=0$, and the products of such distributions that we encounter below are not well defined. To avoid this, we multiply every vertex by the same smooth cutoff function, $\cV_\ell(x)\to\chi(x)\,\cV_\ell(x)$, where $\chi$ equals one in a fixed neighborhood of $x=0$ and vanishes at large $|x|$. The transform $\widetilde\cV_\ell(\xi)$ of the vertex with the cutoff is a smooth function that decays at large $|\xi|$.

At the fixed points the cutoff does not affect the result. As explained below \cref{eq:triangular}, for $v_\ell^2=1$ the product of the vertices in \cref{eq:radialL} is non-negligible only where all the $x_j$'s are within a distance of order $\sqrt{\hat\eta}$ from the shell. The arguments $x_{j-1}-x_j$ of the vertices are then also of order $\sqrt{\hat\eta}$. For small $\hat\eta$ this region is well inside the neighborhood in which $\chi=1$, and the effect of the cutoff vanishes as $\hat\eta\to0$. Away from the fixed points this is not the case. For $\alpha^2\neq1$ the product of the $s$-wave vertices does not decay away from the shell. The extension of the integration in \cref{eq:radialL} to the real line and the introduction of the cutoff are then not justified, and the result below does not apply; see \cref{subsec:RG}.

We now plug \cref{eq:FTvertex} into \cref{eq:radialL}, assigning the variable $\xi_j$ to the $j$-th vertex. Using $x_0=x_L=0$, the product of the vertices becomes
\begin{equation}
\prod_{j=1}^{L}\cV_\ell(x_{j-1}-x_j)
=\int\limits_{\mathbb R^L}\prod_{j=1}^{L}\dd\xi_j\,\widetilde\cV_\ell(\xi_j)\;
\exp\Big[\ii\sum_{j=1}^{L-1}x_j\,(\xi_{j+1}-\xi_j)\Big]\,.
\end{equation}
The radial variable $x_j$ thus appears only in its own propagator and in the phase $e^{\ii x_j(\xi_{j+1}-\xi_j)}$. The radial integrals can then be performed one by one,
\begin{equation}\label{eq:ordering}
\int\limits_{\mathbb R}\frac{\dd x_j}{4\pi}\,
\frac{e^{\ii x_j(\xi_{j+1}-\xi_j)}}{x_j-\ii0}
=\frac{\ii}{2}\,\Theta(\xi_{j+1}-\xi_j)\,.
\end{equation}
For $\xi_{j+1}>\xi_j$ the contour is closed in the upper half plane, where it encloses the pole, and for $\xi_{j+1}<\xi_j$ it is closed in the lower half plane. In terms of the decomposition \cref{eq:nearshell}, the delta function contributes the constant $\ii/4$ and the principal value contributes $\frac{\ii}{4}\sgn(\xi_{j+1}-\xi_j)$. Together they order the variables that are conjugate to the radial momenta. We arrive at
\begin{equation}
T^{(L)}_\ell=(-2\pi\lambda)^L\left(\frac{\ii}{2}\right)^{L-1}
\int\limits_{\xi_1<\cdots<\xi_L}\;
\prod_{j=1}^{L}\dd\xi_j\,\widetilde\cV_\ell(\xi_j)\,.
\end{equation}
The integrand is a symmetric function of the $\xi_j$'s. The ordered region is therefore one of $L!$ regions that contribute equally and that together cover $\mathbb R^L$, so that
\begin{equation}
\int\limits_{\xi_1<\cdots<\xi_L}\;\prod_{j=1}^{L}\dd\xi_j\,\widetilde\cV_\ell(\xi_j)
=\frac1{L!}\bigg[\int\limits_{\mathbb R}\dd\xi\,\widetilde\cV_\ell(\xi)\bigg]^L
=\frac{\big[\cV_\ell(0)\big]^L}{L!}\,,
\end{equation}
where in the last step we used \cref{eq:FTvertex} at $x=0$. Using \cref{eq:calV0}, we conclude that
\begin{equation}\label{eq:TLl}
T^{(L)}_\ell=
\frac{(-2\pi\lambda)^L}{L!}\left(\frac{\ii}{2}\right)^{L-1}
\big[\cV_\ell(0)\big]^L
=-2\ii\,\frac{(-\ii\pi\lambda\,v_\ell)^L}{L!}\,.
\end{equation}
The result depends on the regulated vertex only through its value at zero momentum transfer, where the cutoff equals one. Had we kept only the delta function of each propagator, we would have instead obtained $(\ii/4)^{L-1}$ with no factorial. The ratio between the two is $2^{L-1}/L!$, which equals $1$, $2/3$ and $1/3$ for $L=2,3,4$, in agreement with \cref{eq:T2l,eq:T3,eq:T4}.

\subsection{Resummation}
\label{subsec:resummation}

Summing \cref{eq:TLl} over $L$, the perturbative series exponentiates in every partial wave,
\begin{equation}\label{eq:exponentiation}
S_\ell=1+\frac{\ii}{2}\sum_{L\ge1}T^{(L)}_\ell
=e^{-\ii\pi\lambda\,v_\ell}\,,
\end{equation}
which is our main result \cref{eq:mainSl}. In angle space, \cref{eq:TLl} is equivalent to the recursion relation
\begin{equation}\label{eq:recursion}
T^{(L)}=-2\pi\lambda\,\frac{\ii}{2L}\,
\big(T^{(L-1)}\star V_\alpha\big)\,,\qquad L\ge2\,,
\end{equation}
with the initial condition \cref{eq:T1}. Using \cref{eq:Vconvolution} at $\alpha^2=1$, its solution is
\begin{equation}\label{eq:evenodd}
\begin{aligned}
T^{(2n-1)}(\theta)
&=-2\,\frac{(-1)^{n-1}(\pi\lambda)^{2n-1}}{(2n-1)!}\,V_\alpha(\theta)\,,\\
T^{(2n)}(\theta)
&=-2\ii\,\frac{(-1)^n(\pi\lambda)^{2n}}{(2n)!}\;2\pi\delta(\theta)\,,
\end{aligned}
\qquad n\ge1\,.
\end{equation}
The odd orders sum to a sine and the even orders to a cosine,
\begin{equation}\label{eq:mainT}
T(\theta)=2\ii\,\big(1-\cos(\pi\lambda)\big)\,2\pi\delta(\theta)-2\sin(\pi\lambda)\Big[\alpha+\ii\,\PV\cot\frac\theta2\Big]\,.
\end{equation}
Plugging this into \cref{eq:Sdef} gives \cref{eq:mainS}. The series converges for any $\lambda$.

We note that unitarity alone would not have fixed the coefficients in \cref{eq:TLl}. Had we discarded the principal-value terms at every order, the resulting geometric series would have summed to
\begin{equation}\label{eq:deltaonly}
S_\ell^{(\delta\text{ only})}
=\frac{1-\ii\pi\lambda\,v_\ell/2}{1+\ii\pi\lambda\,v_\ell/2}\,,
\end{equation}
which is also a pure phase. It has the same form as \cref{eq:exponentiation}, with $\pi\lambda/2$ replaced by $\arctan(\pi\lambda/2)$, and differs from it starting at order $\lambda^3$. Interestingly, the same relation between the couplings, $\lambda\to\frac2\pi\arctan\frac{\pi\lambda}{2}$, appears in~\cite{Gabai:2022snc}. There, it is the finite renormalization of the coupling that is needed in order to match the result of the light-cone Hamiltonian computation with the S-matrix of~\cite{Jain:2014nza}. In our computation there is no such renormalization. The difference between \cref{eq:deltaonly} and \cref{eq:exponentiation} is the contribution of the principal-value terms.

\section{Checks and related limits}
\label{sec:checks}

\subsection{Unitarity}
\label{subsec:unitarity}

At leading order in the planar limit the intermediate states consist of a single scalar, see \cref{subsec:ordered}, so the scattering is elastic. Inserting a complete set of one-particle states into $\cT^\dagger\cT=-\ii(\cT-\cT^\dagger)$ and using
\begin{equation}
\int\frac{\dd^2q}{(2\pi)^2\,2E_q}\,2\pi\delta(E_q-E)
=\frac12\int\limits_0^{2\pi}\frac{\dd\theta_q}{2\pi}\,,
\end{equation}
the unitarity condition becomes
\begin{equation}\label{eq:unitarity}
-\ii\,\big[T(\theta)-T^*(-\theta)\big]
=\frac12\int\limits_0^{2\pi}\frac{\dd\theta'}{2\pi}\,
T^*(\theta'-\theta)\,T(\theta')\,.
\end{equation}
In partial waves this is the statement that $|1+\ii T_\ell/2|=1$, which is manifest in \cref{eq:exponentiation}. It is nevertheless instructive to verify it in angle space. Plugging \cref{eq:mainT} into the left-hand side, only the forward term survives and gives $8\pi(1-\cos\pi\lambda)\,\delta(\theta)$. On the right-hand side, the terms with a single cotangent integrate to zero, and the cross terms between the delta function and $V_\alpha$ cancel each other. The remaining two terms are evaluated using \cref{eq:Vconvolution} and give
\begin{equation}
4\pi\,\delta(\theta)\Big[\sin^2(\pi\lambda)+\big(1-\cos(\pi\lambda)\big)^2\Big]
=8\pi\,\big(1-\cos(\pi\lambda)\big)\,\delta(\theta)\,.
\end{equation}
Hence, the forward term in $T$, which results from the sum over the even orders, is necessary for unitarity. Equivalently, the coefficient of the identity in the S-matrix must be $\cos(\pi\lambda)$, as was argued in~\cite{Jain:2014nza} for the $2\to2$ S-matrix.

\subsection{The massless limit and the second fixed point}

Nowhere in the derivation have we assumed that $m\neq0$. For a massless probe with positive energy, the identity \cref{eq:nearshell} holds with $E_q=q$, the vertex is unchanged, and the reduction to \cref{eq:radialL} goes through as is. The S-matrix of a massless scalar is therefore also given by \cref{eq:mainSl,eq:mainS}. In particular, the amplitude has no large logarithms of $E/m$ at high energy, and therefore no Sudakov-type suppression factor.

Similarly, the derivation applies to both fixed points. The collapse onto the energy shell requires only that $\alpha^2=1$, see \cref{eq:triangular}, and the only place where the sign of $\alpha$ enters is the on-shell value $v_0=\alpha$ of the $s$-wave vertex. The two conformal lines therefore differ by the sign of the $s$-wave phase shift only, as stated in \cref{sec:results}.

\subsection{The abelian counterpart and Aharonov--Bohm scattering}
\label{subsec:abelian}

It is instructive to compare with the abelian analogue of our problem: a scalar of unit charge coupled to a $U(1)_k$ Chern--Simons gauge field, in the presence of a Wilson line of charge $Q$ that is dressed by the scalar bilinear as in \cref{eq:line}. In the limit $k,Q\to\infty$ with $Q/k$ held fixed, the line acts as a fixed background and the scalar is free otherwise; see \cref{app:AB}. In the light-cone gauge the perturbative expansion consists of the same ladders, built from the same effective vertex, with $\lambda$ replaced by the AB parameter $\beta$, where $|\beta|=Q/k$.

The only difference is that the insertions on an abelian line commute. Instead of being path ordered, the insertion times are integrated over independently, so that between two consecutive interactions the scalar may propagate either forward or backward in time,
\begin{equation}\label{eq:bothtimeorder}
\int\frac{\dd k^0}{2\pi}\,\frac{-\ii\,e^{-\ii k^0t}}{k^2+m^2-\ii\eta}
=\frac1{2E_k}
\Big[\Theta(t)\,e^{-\ii E_kt}+\Theta(-t)\,e^{\ii E_kt}\Big]\,,
\end{equation}
where we have not displayed the damping factor $e^{-\eta|t|/(2E_k)}$. The first term is the forward propagation of \cref{eq:frequencyL}. Its integral over the time gap $t>0$ gives the resolvent $G_E(k)$, as in \cref{eq:GE}. The second term is new. It describes propagation backward in time, and comes with the time gap $t<0$. Its integral gives
\begin{equation}
\int\limits_{-\infty}^0\dd t\,e^{\ii Et}\,\frac{e^{\ii E_kt}}{2E_k}
=-\ii\,\frac{1}{2E_k\,(E_k+E)}\,.
\end{equation}
Hence, for the abelian line every factor of $G_E(k_j)$ in \cref{eq:OFPT} is replaced by
\begin{equation}
G_E(k)+\frac{1}{2E_k\,(E_k+E)}=\frac{1}{E_k^2-E^2-\ii\eta}\,.
\end{equation}
The denominator of the added term is $E_k+E$ instead of $E_k-E$. For positive energy it is therefore regular on the energy shell, and the only pole is the one of $G_E$. Since the angular structure of the ladder is unchanged, at $\alpha=\pm1$ the radial integration still collapses onto the shell, and a segment that does not have a pole there does not contribute. We conclude that the abelian ladders sum to the same S-matrix, $S_\ell=e^{-\ii\pi\beta v_\ell}$.

In this limit the problem is the one-body Aharonov--Bohm problem, whose exact solution is reviewed in \cref{app:AB}. The two agree, including the forward term and the $s$-wave phase shift, with $\alpha=\sgn\beta$ corresponding to the regular boundary condition at the flux line. This is a check of the prescriptions that we have used in \cref{sec:ladder}, and in particular of the treatment of the regulator $\eta$ and of the principal-value terms. We stress that this comparison holds in the fixed-background limit. At finite $k$ and $Q$ the abelian theory has additional diagrams that we have not considered.

\subsection{Departure from the defect fixed points}
\label{subsec:RG}

For $\alpha^2\neq1$, the partial waves with $\ell\ne0$ are unchanged, but the $s$-wave component of the vertex, $\alpha+\sgn(q-q')$, no longer restricts the intermediate momenta to the energy shell. At two insertions, the constant in \cref{eq:offshell} adds to \cref{eq:T2l} a contribution from all intermediate momenta. Restoring the point-splitting phase, it is
\begin{equation}\label{eq:T2off}
\begin{aligned}
T^{(2)}_0-\ii\pi^2\lambda^2
&=(2\pi\lambda)^2(\alpha^2-1)\int\limits_{m-E}^\infty\frac{\dd u}{4\pi}\,\frac{e^{-\ii\varepsilon(E+u)}}{u-\ii0}\\
&=\pi\lambda^2(\alpha^2-1)\Big[\log\frac{1}{\varepsilon\,(E-m)}-\gamma_E+\frac{\ii\pi}{2}\Big]+O(\varepsilon)\,,
\end{aligned}
\end{equation}
where $\gamma_E$ is the Euler--Mascheroni constant. The integral diverges logarithmically as the point-splitting regulator is removed. The divergence is absorbed into a renormalization of the coefficient of the bilinear in the first-order term, $T^{(1)}_0=-2\pi\lambda\alpha$. Introducing a renormalization energy scale $\mu$, this results in the beta function
\begin{equation}\label{eq:betaalpha}
\beta_\alpha\equiv\mu\,\frac{\dd\alpha}{\dd\mu}=\frac{\lambda}{2}\,(\alpha^2-1)+O(\lambda^2)\,,
\end{equation}
which vanishes at $\alpha=\pm1$. Linearizing around the fixed points, the bilinear on the line has dimension $1\pm\lambda$ at $\alpha=\pm1$. For $\lambda>0$ it is irrelevant at $\alpha=+1$ and relevant at $\alpha=-1$, in agreement with~\cite{Gabai:2022vri,Gabai:2022mya}. Once the divergence is subtracted, the amplitude depends on $(E-m)/\mu$. Hence, away from the fixed points the amplitude does depend on the energy, as well as on the mass. This is the sense in which the energy independence of our result is tied to the conformality of the line.

In the abelian problem of \cref{subsec:abelian} the backward-propagating term in \cref{eq:bothtimeorder} also contributes away from the fixed points. It doubles the coefficient of the logarithm in \cref{eq:T2off}, in accordance with the dimensions $1\pm2|\beta|$ that follow from the behavior $r^{\pm|\beta|}$ of the $s$-wave near the flux line.

\section*{Acknowledgments}

We thank B.~Gabai and D.~Zhong for discussions. MA and AS are supported by the Israel Science Foundation, grant number 1099/24, and by the Binational Science Foundation, grant number 2024187. Claude Code was used for converting the M.Sc.\ thesis of MA into this paper.

\newpage

\appendix
\section{Angular distributions}
\label{app:distributions}

In this appendix we collect the properties of the effective vertex that are used in the main text. We write the vertex \cref{eq:vertex} as
\begin{equation}\label{eq:Kdef}
V_\alpha(\vec k,\vec k')=\alpha+K_\eta(\vec k,\vec k')\,,\qquad
K_\eta(\vec k,\vec k')\equiv\frac{(k+k')^+(k-k')^-}{(k-k')^+(k-k')^--\ii\eta}\,,
\end{equation}
so that $K_\eta$ is the regulated gauge-exchange term. It depends on the magnitudes of the two momenta, $q=|\vec k|$ and $q'=|\vec k'|$, and on the angle between them, $\theta=\theta_{k'}-\theta_k$. Using $k^\pm=|\vec k|\,e^{\pm\ii\theta_k}/\sqrt2$, it reads
\begin{equation}\label{eq:Kgeneral}
K_\eta(q,q';\theta)=\frac{q^2-q'^2+2\ii qq'\sin\theta}{q^2+q'^2-2qq'\cos\theta-2\ii\eta}\,.
\end{equation}

\paragraph{The on-shell vertex.}
For $q=q'=p$, \cref{eq:Kgeneral} becomes
\begin{equation}
K_\eta(p,p;\theta)=\frac{\ii\sin\theta}{1-\cos\theta-\ii\hat\eta/2}
=\ii\,\frac{\dd}{\dd\theta}\log\big(1-\cos\theta-\ii\hat\eta/2\big)\,,
\end{equation}
where $\hat\eta=2\eta/p^2$, as in the main text. As $\hat\eta\to0^+$ the logarithm converges to the real and locally integrable function $\log(1-\cos\theta)$, whose distributional derivative is the principal value of $\cot(\theta/2)$. Equivalently, the real part of $K_\eta(p,p;\theta)$ is
\begin{equation}
\mathrm{Re}\,K_\eta(p,p;\theta)=-\frac{(\hat\eta/2)\,\sin\theta}{(1-\cos\theta)^2+\hat\eta^2/4}\,.
\end{equation}
It is an odd function of $\theta$ that is concentrated at angles of order $\sqrt{\hat\eta}$. Its integral against a smooth function of $\theta$ is of order $\sqrt{\hat\eta}$, and vanishes in the limit. Therefore, as a distribution,
\begin{equation}
\lim_{\eta\to0^+}K_\eta(p,p;\theta)
=\ii\,\PV\cot\frac\theta2\,.
\end{equation}
We stress that this limit holds only when the vertex is integrated against a smooth function. In the ladders with two or more insertions the vertex multiplies other vertices, which vary over the same angles, and $\eta$ has to be kept finite; see \cref{subsec:collapse}.

\paragraph{Fourier coefficients.}
Abel summation of the geometric series gives, as distributions on the circle,
\begin{equation}\label{eq:Abel}
\sum_{\ell\ge1}e^{\ii\ell\theta}
=\pi\delta(\theta)-\frac12+\frac{\ii}{2}\,\PV\cot\frac\theta2
\qquad\Rightarrow\qquad
\ii\,\PV\cot\frac\theta2
=\sum_{\ell\neq0}\sgn(\ell)\,e^{\ii\ell\theta}\,.
\end{equation}
This is \cref{eq:vl}. Multiplying the Fourier coefficients, we have
\begin{equation}\label{eq:cotcot}
\int\limits_0^{2\pi}\frac{\dd\theta'}{2\pi}\;
\PV\cot\frac{\theta'}2\;\PV\cot\frac{\theta-\theta'}2
=1-2\pi\delta(\theta)\,,
\end{equation}
which is the identity used in~\cite{Jain:2014nza}. Together with the vanishing of the average of the principal value of the cotangent, it gives \cref{eq:Vconvolution}.

\paragraph{The vertex near the energy shell.}
We now derive \cref{eq:calV}. The partial waves of the vertex, defined in \cref{eq:Voffshell}, are obtained by projecting \cref{eq:Kdef} onto $e^{\ii\ell\theta}$. With $K_\eta$ given in \cref{eq:Kgeneral}, this reads
\begin{equation}\label{eq:Vproject}
V_{\alpha,\ell}(q,q')=\alpha\,\delta_{\ell,0}
+\int\limits_{-\pi}^{\pi}\frac{\dd\theta}{2\pi}\,e^{-\ii\ell\theta}\,K_\eta(q,q';\theta)\,.
\end{equation}
Let $q=p(1+x)$ and $q'=p(1+x')$ with $|x|,|x'|\ll1$, and set $d=x-x'$. We write $K_\eta$ as the sum of its value at $d=0$ and the difference. As $\eta\to0$, the former is the on-shell gauge-exchange term, whose Fourier coefficients are $\sgn(\ell)$ for $\ell\neq0$ and zero for $\ell=0$; see \cref{eq:Abel}. Together with $\alpha\,\delta_{\ell,0}$ they give $v_\ell$. The difference is non-negligible only at angles of order $|d|$ and $\sqrt{\hat\eta}$, where
\begin{equation}
K_\eta-K_\eta\big|_{d=0}\simeq\frac{2\,(d+\ii\theta)}{d^2+\theta^2-\ii\hat\eta}-\frac{2\ii\theta}{\theta^2-\ii\hat\eta}\,.
\end{equation}
In its contribution to \cref{eq:Vproject} we may therefore set $e^{-\ii\ell\theta}\to1$ for fixed $\ell$, and extend the integration over $\theta$ to the real line. The terms that are odd in $\theta$ drop out, and we remain with
\begin{equation}
\int\limits_{-\infty}^{\infty}\frac{\dd\theta}{2\pi}\,\frac{2d}{d^2+\theta^2-\ii\hat\eta}=\frac{d}{\sqrt{d^2-\ii\hat\eta}}\,,
\end{equation}
where the square root has a positive real part. Adding the two pieces, we find that near the shell
\begin{equation}
V_{\alpha,\ell}(q,q')\;\to\;v_\ell+\frac{d}{\sqrt{d^2-\ii\hat\eta}}=\cV_\ell(x-x')\,,
\end{equation}
which is \cref{eq:calV}. For $\hat\eta\to0$ at fixed $d\neq0$ it reduces to $v_\ell+\sgn(d)$, in agreement with \cref{eq:Voffshell} near the shell.

\section{The forward contribution at two insertions}
\label{app:twoloop}

In this appendix we evaluate the two-insertion contribution \cref{eq:T2start} directly in angle space. For definiteness we take $\alpha=+1$; the case $\alpha=-1$ is analogous.

As explained in \cref{subsec:collapse}, the angular integral vanishes at $q\ne p$, so we focus on the neighborhood of the energy shell. On the shell, $q=p$, and with $z=e^{\ii(\theta_k-\theta_p)}$, the regulated angular integral is
\begin{equation}
\begin{aligned}
I_\eta(\theta)=\oint\limits_{|z|=1}\frac{\dd z}{2\pi\ii\,z}
&\left[1+\frac{(1+z)(1-z^{-1})}{(1-z)(1-z^{-1})-\ii\hat\eta}\right]
\left[1+\frac{(z+e^{\ii\theta})(z^{-1}-e^{-\ii\theta})}
{(z-e^{\ii\theta})(z^{-1}-e^{-\ii\theta})-\ii\hat\eta}\right]\,,
\end{aligned}
\end{equation}
where $\hat\eta=2\eta/p^2$. The denominator of the first factor vanishes at $z_\pm=1\pm a+O(\hat\eta)$, with
\begin{equation}
a\equiv e^{-\ii\pi/4}\sqrt{\hat\eta}\,,
\end{equation}
and that of the second factor at $e^{\ii\theta}z_\pm$. The apparent pole at $z=0$ cancels, and only $z_-$ and $e^{\ii\theta}z_-$ are inside the unit circle. Summing their residues and dropping terms that vanish as $\eta\to0$, we find
\begin{equation}\label{eq:Ieta}
I_\eta(\theta)=
\frac{2a\,(1+e^{\ii\theta})}
{a^2(1+e^{\ii\theta})^2-(e^{\ii\theta}-1)^2}
\;\simeq\;\frac{4a}{\theta^2+4a^2}\,,
\end{equation}
where the last form holds for $|\theta|\ll1$. At any fixed $\theta\neq0$ this vanishes as $\eta\to0$, in agreement with \cref{eq:offshell}. In the forward direction, however, the two poles approach each other and pinch the integration contour. Since $\mathrm{Re}\,a>0$, we have
\begin{equation}\label{eq:deltaL2}
\lim_{\eta\to0}I_\eta(\theta)=2\pi\delta(\theta)\,,
\end{equation}
which is the regulated form of \cref{eq:Vconvolution} at the fixed point.

Away from the shell, the regulated angular integral is non-zero only in a window of relative width $\sqrt{\hat\eta}$ around $q=p$, where it is an even function of $q-p$ to leading order; see \cref{subsec:nearshell}. The principal-value part of the radial measure \cref{eq:nearshell} therefore integrates to zero, while the delta-function part sets $q=p$ and gives $\ii/4$. Combining this with \cref{eq:deltaL2}, we find
\begin{equation}
T^{(2)}(\theta)=(-2\pi\lambda)^2\,\frac{\ii}{4}\;2\pi\delta(\theta)\,,
\end{equation}
in agreement with \cref{eq:T2}. This computation makes explicit why setting $q\neq p$ in \cref{eq:Ifull} before imposing the elastic kinematics misses the contribution.

\section{The principal-value contact identity}
\label{app:PV}

In this appendix we derive the identity \cref{eq:PVPV}. Consider three real variables that sum to zero, $a+b+c=0$. For $\eta>0$ we have
\begin{equation}\label{eq:zerorelation}
\frac1{(a-\ii\eta)(b-\ii\eta)}
+\frac1{(b-\ii\eta)(c+2\ii\eta)}
+\frac1{(c+2\ii\eta)(a-\ii\eta)}=0\,,
\end{equation}
because, over a common denominator, the numerator is the sum of the three shifted variables, $(a-\ii\eta)+(b-\ii\eta)+(c+2\ii\eta)=0$. Any two of the three variables are independent, so each term has a well-defined limit as $\eta\to0^+$, which is the product of the boundary values
\begin{equation}
\frac1{a-\ii0}=\PV\frac1a+\ii\pi\delta(a)\,,\qquad
\frac1{b-\ii0}=\PV\frac1b+\ii\pi\delta(b)\,,\qquad
\frac1{c+\ii0}=\PV\frac1c-\ii\pi\delta(c)\,.
\end{equation}
The terms with a single delta function cancel. For example, the coefficient of $\ii\pi\delta(a)$ is $\PV\frac1b+\PV\frac1c$, which vanishes at $a=0$, where $c=-b$. In the terms with two delta functions we use $\delta(a)\delta(b)=\delta(b)\delta(c)=\delta(c)\delta(a)$, which holds on the plane $a+b+c=0$. The real part of \cref{eq:zerorelation} then gives
\begin{equation}\label{eq:abc}
\PV\frac1a\,\PV\frac1b+
\PV\frac1b\,\PV\frac1c+
\PV\frac1c\,\PV\frac1a
=-\pi^2\delta(a)\delta(b)\,.
\end{equation}
Setting $a=-x$, $b=x-y$ and $c=y$, which are the three momentum transfers of the three-insertion ladder, this becomes \cref{eq:PVPV}.

In \cref{subsec:nearshell} this identity is integrated against $\cV_\ell(a)\cV_\ell(b)\cV_\ell(c)$, which is invariant under permutations of $a$, $b$ and $c$. The three terms on the left-hand side of \cref{eq:abc} therefore have equal integrals, and each of them equals $-\frac{\pi^2}{3}[\cV_\ell(0)]^3$. In particular, the double principal value in \cref{eq:PVdelta2} is $-\PV\frac1a\,\PV\frac1c$ and integrates to $+\frac{\pi^2}{3}v_\ell^3$. Comparing with the factor of $(\ii\pi)^2$ that comes with the two delta functions, we find that the double principal-value term equals $-1/3$ of the double delta-function term.

\section{Aharonov--Bohm scattering}
\label{app:AB}

Aharonov--Bohm scattering usually refers to the scattering of a non-relativistic charged particle off an infinitely thin static flux line~\cite{Aharonov:1959fk,Ruijsenaars:1983ab}. In this appendix we review it for a relativistic scalar, in the conventions of the main text. The computation is practically the same. Because the flux line is static, the energy of the scalar is conserved, and at fixed energy the relativistic and the non-relativistic wave equations coincide. The only difference between the two is the dispersion relation of the external particle, $E=\sqrt{p^2+m^2}$ instead of $E=m+p^2/2m$. In particular, as a function of the scattering angle the S-matrix is the same, and we refer to both as AB scattering.

\paragraph{The fixed-background limit.}
Consider a scalar of unit charge coupled to an abelian gauge field, $D_\mu=\partial_\mu-\ii A_\mu$, in the background of a flux $\Phi$ that is localized at the origin of the transverse plane. Outside the origin the field strength vanishes, and in polar coordinates $(r,\theta)$ the background can be taken to be $A_\theta=\Phi/2\pi$. The scalar is sensitive to the flux only through the phase $e^{\ii\Phi}$ that it acquires upon encircling it. We parametrize it by
\begin{equation}\label{eq:betadef}
D_\theta=\partial_\theta+\ii\beta\,,\qquad \beta\equiv-\frac{\Phi}{2\pi}\,.
\end{equation}
Reversing the orientation of the plane takes $\beta\to-\beta$. In $U(1)_k$ Chern--Simons theory such a flux line is produced by a Wilson line of charge $Q$, with $|\beta|=Q/k$. Treating it as a fixed background is justified in the limit $k,Q\to\infty$ with $Q/k$ held fixed, in which the backreaction of the scalar on the gauge field and the scalar self-interactions are suppressed~\cite{Aharony:2023amq}.

\paragraph{Partial waves.}
The scalar obeys $(D_\mu D^\mu-m^2)\phi=0$. For $\phi=e^{-\ii Et}e^{\ii\ell\theta}R_\ell(r)$ and $p=\sqrt{E^2-m^2}$ this becomes the Bessel equation
\begin{equation}
\left[\partial_r^2+\frac1r\,\partial_r+p^2-
\frac{(\ell+\beta)^2}{r^2}\right]R_\ell(r)=0\,.
\end{equation}
The energy and the mass enter only through $p$, which can be scaled out. For a non-relativistic particle one finds the same equation, with $p=\sqrt{2m(E-m)}$. The solution that is regular at the origin is $R_\ell=J_{|\ell+\beta|}(pr)$. At large distance it behaves as
\begin{equation}
J_{|\ell+\beta|}(pr)\;\simeq\;\frac{e^{\frac{\ii\pi}{2}(|\ell+\beta|-|\ell|)}}{\sqrt{2\pi pr}}\Big[e^{-\ii(pr-\frac{\pi}{2}|\ell|-\frac\pi4)}+S_\ell\;e^{\ii(pr-\frac{\pi}{2}|\ell|-\frac\pi4)}\Big]\,,
\end{equation}
where the phase of the outgoing wave relative to the one of the free solution, $J_{|\ell|}(pr)$, is
\begin{equation}\label{eq:SlAB}
S_\ell^{\rm reg}=e^{\ii\pi(|\ell|-|\ell+\beta|)}=
\begin{cases}e^{-\ii\pi\beta\,\sgn(\ell)}\,,&\ell\neq0\,,\\ e^{-\ii\pi|\beta|}\,,&\ell=0\,,\end{cases}
\qquad |\beta|<1\,.
\end{equation}
Summing over the partial waves using \cref{eq:Abel}, we find
\begin{equation}\label{eq:SAB}
S^{\rm reg}(\theta)=\sum_{\ell\in\mathbb Z}S^{\rm reg}_\ell\,e^{\ii\ell\theta}=2\pi\cos(\pi\beta)\,\delta(\theta)
+\sin(\pi\beta)\,\PV\cot\frac\theta2-\ii\,|\sin(\pi\beta)|\,.
\end{equation}
The scattering amplitude $f(\theta)$, defined by the asymptotic form $e^{\ii\vec p\cdot\vec x}+f(\theta)\,e^{\ii pr}/\sqrt r$ of the wave function, is related to it by
\begin{equation}
f(\theta)=\frac{e^{-\ii\pi/4}}{\sqrt{2\pi p}}\,
\big[S(\theta)-2\pi\delta(\theta)\big]\,,
\end{equation}
so that $\dd\sigma/\dd\theta=|f(\theta)|^2$ away from the forward direction. Apart from the kinematical factor of $1/\sqrt p$, it depends only on the scattering angle and on $\beta$.

\paragraph{Boundary conditions.}
For $|\ell+\beta|\ge1$ the second solution of the radial equation is not normalizable at the origin. For $|\beta|<1$ and $\ell=0$, however, both $r^{|\beta|}$ and $r^{-|\beta|}$ are locally square integrable and a boundary condition at the flux line has to be specified. This is a choice of a self-adjoint extension or, equivalently, of the coefficient of a contact interaction at the origin~\cite{Amelino-Camelia:1994xrl,Bergman:1993kq,Bak:1994dj}. A generic choice introduces a scale. The two scale-invariant choices are the regular one, used above, and the singular one, in which $J_{|\beta|}$ is replaced by $J_{-|\beta|}$ in the $s$-wave, so that
\begin{equation}
S_0^{\rm sing}=e^{+\ii\pi|\beta|}\,,
\end{equation}
while all the other partial waves are unchanged.

\paragraph{Comparison.}
The planar S-matrix \cref{eq:mainSl} coincides with \cref{eq:SlAB} upon setting $\beta=\lambda$. The stable line, $\alpha=\sgn\lambda$, corresponds to the regular boundary condition and the unstable line, $\alpha=-\sgn\lambda$, to the singular one. The comparison thus fixes the boundary condition at the line, in addition to the flux parameter.


\end{document}